\documentclass[fleqn,usenatbib]{mnras}

\usepackage{newtxtext,newtxmath}

\usepackage[T1]{fontenc}

\DeclareRobustCommand{\VAN}[3]{#2}
\let\VANthebibliography\thebibliography
\def\thebibliography{\DeclareRobustCommand{\VAN}[3]{##3}\VANthebibliography}

\usepackage{soul}
\usepackage{color}

\usepackage{graphicx}	
\usepackage{amsmath}	

\title[EVN imaging of PSO J1011$-$01]{EVN imaging of the z = 5.56 blazar candidate PSO J1011$-$01}

\author[Qi Y]{Q. Yuan,$^{1}$
P. F. Jiang,$^{2,3}$\thanks{E-mail: jiangpengfei@xao.ac.cn}
M. Zhang, $^{2,4,5}$
N. Chang, $^{2}$
Y. Xu, $^{1,4}$
X. C. Li, $^{6}$
Y. T. He, $^{1,4}$
\and
Y. You, $^{1,4}$
and L. Cui$^{2,4,5}$\thanks{E-mail: cuilang@xao.ac.cn}
\\
$^{1}$Changchun Observatory, National Astronomical Observatories, Chinese Academy of Sciences, Changchun 130117, China\\
$^{2}$State Key Laboratory of Radio Astronomy and Technology, Xinjiang Astronomical Observatory, CAS, 150 Science 1-Street, Urumqi 830011, China
\\
$^{3}$East Asian Observatory, 660 N. A’ohoku Place, Hilo, HI 96720, USA\\
$^{4}$School of Astronomy and Space Science, University of Chinese Academy of Sciences, No.1 Yangihu East Road, Beijing 101408, China\\
$^{5}$Xinjiang Key Laboratory of Radio Astrophysics, 150 Science 1-Street, Urumqi 830011, China\\
$^{6}$Faculty of Science, Beihua University, Jilin City 132013, China
}

\date{Accepted XXX. Received YYY; in original form ZZZ}

\pubyear{\the\year{}}

\begin{document}
\label{firstpage}
\pagerange{\pageref{firstpage}
\pageref{lastpage}}
\maketitle

\begin{abstract}

High-redshift blazars at $z > 4$ are crucial for investigating the rapid growth of supermassive black holes, the co-evolution of black holes and relativistic jets, and the demographics of the early jetted AGN population.
We present the first 1.7 GHz European VLBI Network (EVN) observations of PSO~J1011$-$01, a radio-selected but X-ray-undetected blazar candidate at $z=5.56$. 
The EVN observations reveal a radio source that is spatially resolved on milliarcsecond scales.
The fitted Gaussian component reaches a brightness temperature of   
$T_{\rm b}\simeq5.9\times10^{8}$~K
, strongly supporting a compact AGN-related non-thermal synchrotron origin and ruling out thermal or star-formation-related radio emission. 
However, this brightness temperature alone does not provide compelling evidence for strong relativistic Doppler boosting; nevertheless, moderate Doppler boosting cannot be ruled out due to the limitations of a single-epoch, single-frequency measurement. 
The EVN observations recover nearly 90\% of the non-simultaneous radio flux density measured by previous arcsecond-resolution observations, indicating that the radio emission is highly compact and dominated by parsec-scale structures on parsec scales.
The case of PSO~J1011$-$01 highlights the importance of high-resolution Very Long Baseline Interferometry (VLBI) observations in characterizing compact
radio emission and assessing the blazar nature of sources
whose X-ray diagnostics remain inconclusive.

\end{abstract}




\section{Introduction}
A major unresolved question in modern astrophysics is how supermassive black holes (SMBHs) with masses of $\sim10^{9}\,M_{\odot}$ formed within the first billion years of cosmic history~\citep{Banados.18.na,Wangfeige.21.apj,Fan.23.araa}.
The existence of such massive black holes at high redshift places stringent constraints on their seed masses, accretion rates, radiative efficiencies, and duty cycles.
Proposed solutions generally invoke massive black-hole seeds, sustained near- or super-Eddington accretion, reduced radiative efficiencies, or a combination of these processes~\citep[and references therein]{Volonteri.15.apj,Pacucci.22.mn,Metha.26.na}.
Relativistic jets provide an important channel of kinetic Active galactic nucleus (AGN) feedback and may play a key role in regulating the co-evolution of massive galaxies and their central SMBHs~\citep{Ghisellini.13.mn,Su.25.mn}.
However, only a small number of jetted AGN have so far been identified at $z\gtrsim5.5$, close to the end of the first billion years of cosmic history~\citep{Sbarrato.26.arxiv}.

Identifying jetted AGN at very high redshift is observationally challenging. Distant radio sources have low observed flux densities, and their detection is often limited by the sensitivity of current surveys and instruments.
In this context, blazars provide a particularly valuable subset of the jetted AGN population.
They are generally interpreted as radio-loud AGN whose relativistic jets are viewed at small angles to the line of sight, so that their emission is strongly affected by relativistic beaming~\citep{Urry.95.pasa}. 
This Doppler boosting enhances the observed
flux density and variability, making blazars more readily detectable than misaligned jetted AGN at comparable intrinsic luminosities.
Moreover, each detected high-redshift blazar implies a much larger parent population of jetted AGN with jets oriented at larger, or more generally random, angles to the line of sight, making blazars useful probes of massive black holes powering radio-loud AGN in the early Universe.
Recent discoveries have extended the known blazar population into the epoch of reionization. A prominent example is VLASS~J041009.05$-$013919.88, currently the highest-redshift known blazar at $z_{\rm [C,II]}=6.9964$, when the Universe was only $\sim$750 Myr old. Its blazar classification is supported by multiwavelength evidence, including strong radio variability, a dominant compact Very Long Baseline Array (VLBA)-scale radio core component, and luminous X-ray emission with a flat spectrum~\citep{Banados.25.na}.

Their multiwavelength spectral energy distributions (SEDs), extending from the radio to the X-ray and $\gamma$-ray, typically show two board bumps.
Only a small number of high-redshift ($z>3$) blazars have so far been detected with Fermi-LAT (Large Area Telescope)~\citep[e.g.,][]{Kreter.20.apj,Zhang.26.apj}, owing to their large luminosity distances and the expected shift of their high-energy SED peaks toward the MeV/hard-X-ray band, below the GeV range.
Among these, J1430$+$4204 at $z=4.72$ has been reported as the most distant gamma-ray-detected blazar
\citep{Gokus.25.apj}.
Hard and luminous X-ray emission is a hallmark of blazars, reflecting strongly Doppler-boosted inverse-Compton radiation from relativistic jets aligned close to the observer's line of sight.
In the radio band, blazars are typically characterized by flat radio spectra, significant flux-density variability, and compact core or core–jet structures on VLBI scales. 
High-resolution VLBI observations provide direct constraints on compact jet structures and brightness temperatures, offering an independent approach to identifying relativistic jets in high-redshift radio-loud AGNs~\citep{An.20.na,Liu.24.aa,Krezinger.26.apjs}.

X-ray observations provide an important diagnostic of high-redshift blazars. Studies of $z>4$ Cosmic Lens All-Sky Survey (CLASS) blazar candidates have shown that high-redshift blazars are, on average, more X-ray luminous relative to their radio emission than low-redshift blazars by a factor of $2.4\pm0.5$ \citep{Ighina.19.mn}. This enhancement may be related
to the increasing energy density of the cosmic microwave background at high redshift, which can boost inverse-Compton scattering of cosmic microwave background (CMB) photons by relativistic jet electrons. However, X-ray and radio diagnostics of high-redshift blazar candidates do not always lead to the same classification. For example, J222032$+$002537 (hereafter J2220$+$0025) was identified as a blazar candidate on the basis of its hard and luminous X-ray emission, but subsequent radio imaging revealed a weak, low-brightness-temperature core embedded in a lobe-dominated structure, arguing against a conventional strongly Doppler-boosted blazar interpretation \citep{Sbarrato.15.mn,Cao.17.mn}. Conversely,
some radio-selected high-redshift blazar candidates show compact or flat-spectrum radio emission but weak or ambiguous X-ray properties.
A relevant example of the latter case is DES~J014132.4$-$542749.9 (hereafter DES~J0141$-$5427) at $z\simeq5$, an exceptionally radio-luminous but ``X-ray-weak'' blazar. It lies in the low X-ray-to-radio luminosity-ratio tail of the blazar population, with only $\sim2\%$ of low-redshift flat-spectrum radio quasars (FSRQs) showing similarly low
$X_{\rm R}$ values. Nevertheless, its blazar classification is supported by its broadband radio properties and by subsequent Long Baseline Array (LBA) VLBI detections of compact, flat-spectrum radio emission at 1.7 and 8.5 GHz \citep{Belladitta.19.aa,Gabany.23.pasa}.

PSO~J1011$-$01 provides an important opportunity to test whether ``X-ray-weak'', radio-selected blazar candidates also exist at even earlier cosmic epochs. 
The source was selected through cross-matching in the RACS-low radio survey~\citep{Mcconnell.20.pasa}, the DES survey~\citep{Abbott.21.apjs}, and the Pan-STARRS survey~\citep{Chamber.16.archive}, using the Lyman-break technique (i.e., dropout method; \citealt{Steidel.96.apj}).
Additional spectroscopic observations verified the high-redshift nature of the object, with the redshift determination.
Its radio emission has been detected in multiple surveys from 150 MHz to 3 GHz, as well as in Australia Telescope Compact Array (ATCA) observations at 5.5 and 9 GHz. Previous radio analysis found a flat spectrum($\alpha_{\rm r}=0.40\pm0.03$) and a high radio loudness (R = 380$\pm$70), suggesting a compact jet contribution and making PSO~J1011$-$01 a promising radio-selected blazar candidate. 
However, the source was not detected in a 30 ks Swift-XRT observation, implying an upper limit of $F_{0.5-10 {\rm keV}}<8\times10^{-15}\ {\rm erg \ cm^{-2}\ s^{-1}}$ and $L_{2-10 {\rm keV}}<1.1\times10^{45}$ ${\rm erg s^{-1}}$~\citep{Ighina.24.aa}. This X-ray non-detection makes the blazar interpretation ambiguous from X-ray diagnostics and motivates milliarcsecond-resolution VLBI observations to directly search for compact parsec-scale jet emission.

In this paper, we report the first VLBI detection of PSO~J1011$-$01 with the  European VLBI Network (EVN), enabling us to assess its blazar nature 
through milliarcsecond-scale radio imaging. The EVN observations and data reduction are described in Section~2. The results are presented in Section~3 and discussed in Section~4. We summarize our findings in Section~5.

\section{OBSERVATION AND DATA REDUCTION}

A three-hour EVN observation at 1.7 GHz was executed on 2025 October 23 under project code EY053. Participating facilities included the Jodrell Bank Lovell 76\,m, Westerbork 25\,m, Effelsberg 100\,m, Medicina 32\,m, Onsala 25\,m, Urumqi 26\,m, Toru\'n 32\,m, and Hartebeesthoek 26\,m radio telescopes. The phase-referencing technique \citep{Beasley1995} was adopted to ensure robust data quality across both short and long baselines given the relatively faint nature of the target source PSO J1011$-$01, which exhibited a flux density of $\sim$ 8.5 mJy in the RACS-low survey \citep{McConnell2020}. 
J1010$-$0200, a bright source ($\sim$ 0.3 Jy) located 0.56$^{\circ}$ from the target, was selected from the \textit{Astrogeo Centre}\footnote{\url{http://astrogeo.org/calib/search.html}} as the phase-referencing calibrator. The phase-referencing cycle was 5.5 min, allocating 4 min to the target source, 1 min to the calibrator, and 0.5 min to the antenna slew gap. Additionally, the bright source 4C\,39.25 was observed via a short scan at the beginning of our observations to function as the fringe-finder. The data recording rate was 1024 Mbps at each station (full polarization, 4$\times$32\,MHz subbands, two-bit per sample). The data from each station were transferred to the Joint Institute for VLBI in Dwingeloo, the Netherlands, and correlated using the \textsc{sfxc} software correlator \citep{Keimpema2015}.

The correlated data were reduced in the NRAO Astronomical Image Processing System \citep[\textsc{aips},][]{Greisen2003} following the standard calibration procedure in the \textsc{aips} Cookbook\footnote{\url{http://www.aips.nrao.edu/cook.html}}. Data affected by antenna slewing, settling, or known pointing and recording issues were pre-flagged via the flag table accompanying the dataset. Data exhibiting low natural fringe rates due to weather degradation, instrumental failures, or radio frequency interference (RFI) were also excluded. Ionospheric corrections were then performed by applying a global ionospheric model derived from the Jet Propulsion Laboratory, and a parallactic angle correction was run for those alt-az mounted antennas. We performed a priori amplitude calibration using the gain curves and system temperature measurements from each antenna. Manual instrumental phase and bandpass calibrations were subsequently executed using the fringe-finder source 4C\,39.25. Global fringe-fitting was then carried out on both the fringe-finder 4C 39.25 and the phase-referencing calibrator J1010$-$0200. The calibrated visibility data for both sources were exported and then ‌imported into \textsc{difmap} \citep{Shepherd1994} for imaging and self-calibration‌. The antenna-based gain correction factors were derived from the bright source 4C 39.25 and applied to the full dataset. The clean component model obtained for the phase-referencing calibrator was imported back into \textsc{aips} to re-run the global fringe fitting, and the resulting phase solutions were interpolated to the target source. To refine the time-dependent amplitude calibration, the phase-referencing calibrator model was used to derive amplitude self-calibration corrections on a 20 min timescale, with these corrections subsequently transferred to the target source \citep[e.g.][]{Deller2019ApJ...875..100D}. Finally, we imported the calibrated visibility data of the target source into \textsc{difmap} for imaging. The data were averaged to 0.5 min and no self-calibration was performed.

\section{RESULTS}
The naturally weighted image of PSO J1011$-$01 at 1.658 GHz is shown in Fig.~\ref{tab:clean_map}. The image shows a slight morphological deviation of the target from the restoring beam, even though no distinct multi-component structure is detected. We fit a 2D Gaussian component to the visibilities of the target. The best-fit value and uncertainties are summarized in Table~\ref{tab:modelfit}. 
The statistical uncertainties in the fitted flux density and component size were estimated using the analytical approximations adopted by~\citet{Lee.08.aj} , following~\citet{Fomalont.99.aspc}. For the flux density, an additional 10\% systematic uncertainty in the absolute flux-density scale\citep{EVNGuide} was added in quadrature to the statistical uncertainty.
We found that the position angle of the source is not aligned with that of the restoring beam, and that the source is measurably elongated along its major axis relative to the restoring beam. This indicates that the source is resolved in the current observation. 

We assessed the resolution limit separately along each component axis following \citet{Lobanov.05.arxiv}. For natural weighting, the minimum resolvable angular size $\theta_{\rm lim}$ along position angle $\chi$ is
\begin{equation}
\theta_{\rm lim}(\chi)
=
b_{\chi}
\left[
\frac{4\ln 2}{\pi}
\ln\left(\frac{\mathrm{SNR}}{\mathrm{SNR}-1}\right)
\right]^{1/2},
\end{equation}
where SNR is the signal-to-noise ratio of the target, $b_\chi$ is the projected beam full width at half-maxiumum (FWMH) along position angle $\chi$: 
\begin{equation}
b_{\chi}
=
\left[
b_{\rm maj}^{2}\cos^{2}(\chi-\phi)
+
b_{\rm min}^{2}\sin^{2}(\chi-\phi)
\right]^{1/2}.
\end{equation}
Here, $b_{\rm maj}$ and $b_{\rm min}$ are the major- and
minor-axis FWHM of the restoring beam, respectively,
and $\phi$ is its major-axis position angle, measured
from north through east. We estimated minimum resolvable sizes of $3.20$~mas and
$1.02$~mas along the component major and minor axes,
respectively. The major axis of PSO J1011$-$01 is substantially larger than the corresponding minimum resolvable size, verifying that the source is resolved along a direction close to east-west.

The position information was extracted from the image plane \citep[e.g.][]{Deller2019ApJ...875..100D} in Fig.~\ref{tab:clean_map}. The target source PSO J1011$-$01 is located at $\alpha_{\rm J2000} =10^{\rm h}11^{\rm m}55\fs538315\pm0.6$\,mas, $\delta_{\rm J2000}=-01\degr30\arcmin52\farcs73660\pm0.5$\,mas. Here, the position error of the source accounts for the statistical error measured in the image ($\sigma_{\alpha}=0.48$\,mas, $\sigma_{\delta}=0.14$\,mas), the astrometric error due to the residual unmodelled ionosphere \citep[0.3\,mas;][]{Rioja2020}, and the position error of the phase-referencing source,
which is located at $\alpha_{\rm J2000} =10^{\rm h}10^{\rm m}51\fs666692\pm0.08$\,mas, $\delta_{\rm J2000}=-02\degr00\arcmin19\farcs57450\pm0.18$\,mas \citep{Charlot2020}. The astrometric uncertainties ($\sigma_{\alpha}=0.05$\,mas, $\sigma_{\delta}=0.03$\,mas) arising from the troposphere, station coordinate and Earth orientation errors are neglected, as these are smaller contributions.

The rest-frame brightness temperature of the fitted
Gaussian component was calculated following \citet{Kovalev.05.aj}:
\begin{equation}
T_{\rm b}
=
1.22\times10^{12}
\frac{S_{\nu}(1+z)}
{\nu_{\rm obs}^{2}\theta'_{\rm maj}\theta'_{\rm min}}
\ {\rm K},
\end{equation}
where $S_{\nu}$ is the integrated flux density in Jy,
$\nu_{\rm obs}$ is the observing frequency in GHz,
and $\theta'_{\rm maj}$ and $\theta'_{\rm min}$ are
the fitted Gaussian FWHM axes in mas.
We derived a rest-frame brightness temperature of
$T_{\rm b}\simeq5.9\times10^{8}$~K.
This high brightness temperature supports an
AGN-related non-thermal synchrotron origin for the
detected radio emission
\citep{Condon.92.araa,Middelberg.08.rpph}.
The value is comparable to the median L-band brightness
temperature of $5.9\times10^{8}$~K reported by
\citet{Krezinger.24.aa} for their compilation of
VLBI-observed radio sources at $z>5$.

\begin{figure}
    \centering
    \includegraphics[width=0.95\linewidth]{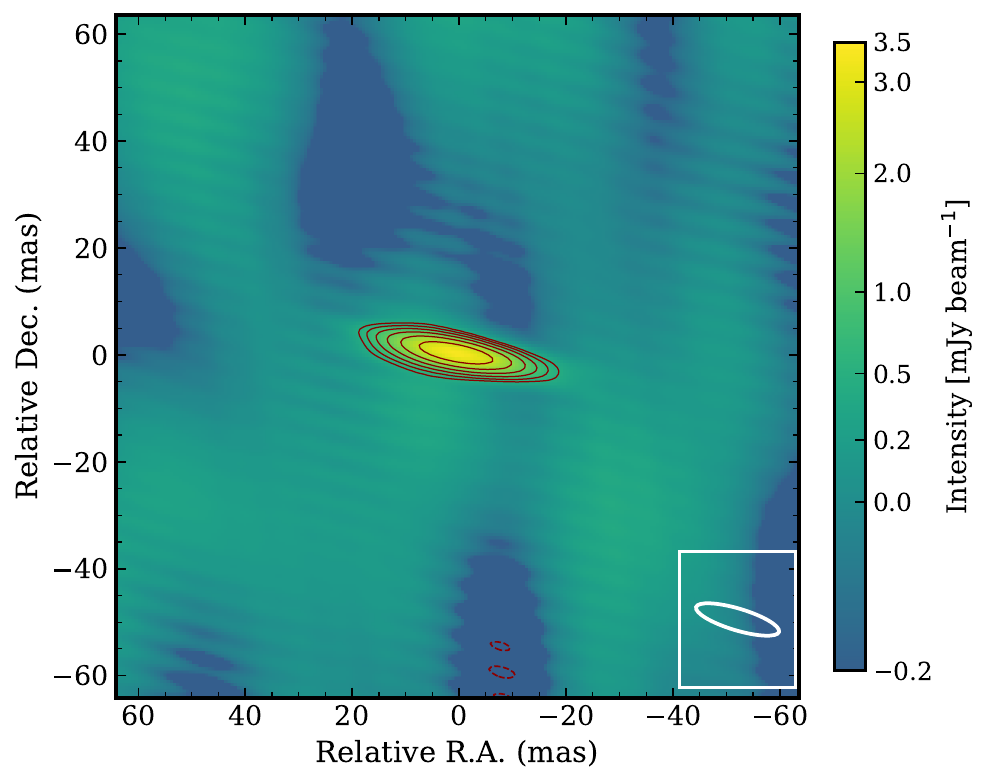}
    \caption{Naturally weighted EVN CLEAN image of PSO J1011-01 at 1.658 GHz.
    The colour scale represents the intensity in units of $\mathrm{mJy~beam^{-1}}$.
    Contours are plotted at
    $3\sigma \times (1, \sqrt{2}, 2, 2\sqrt{2}, 4, 4\sqrt{2})$,
    with $\sigma = 150
    ~\mu\mathrm{Jy~beam^{-1}}$.
    The restoring beam, indicated by the white ellipse in the lower-right corner of the figure, has FWHM dimensions of
$16.2 \times 4.1$~mas$^2$ and a major-axis position angle
of $73\fdg3$, measured from north through east.}

    \label{fig:image}
\end{figure}

\begin{table*}
\centering
\caption{
Single elliptical Gaussian model-fit parameters for the EVN visibility data.
}
\label{tab:clean_map}

\begin{tabular}{lccccc}
\hline
$S_{\rm int}$ &
$\theta'_{\rm FWHM}$ &
$\theta_{\rm lim,maj}$ &
$\theta_{\rm lim,min}$ &
$\chi$\\
(mJy) &
(mas) &
(mas) &
(mas) &
(°)\\
\hline 
$5.43 \pm 1.35$ & 
$(15.93\pm 3.31)\times(1.67 \pm 0.35)$ &
3.20 & 
1.02 &
84.6\\
\hline
\label{tab:modelfit}
\end{tabular}

\vspace{0.5em}

\begin{minipage}{0.49\textwidth}
\footnotesize
\textit{Note.}
The parameter $\theta'_{\rm FWHM}$ represents the fitted FWHM size of the elliptical Gaussian component.
$\theta_{\rm lim,maj}$ and $\theta_{\rm lim,min}$ are
the minimum resolvable angular sizes calculated along
the major and minor axes of the fitted Gaussian
component, respectively. 
$\chi$ is the position angle of the fitted major axis,
measured from north through east.

\label{tab:modelfit}
\end{minipage}

\end{table*}

\section{DISCUSSION}
\subsection{Doppler boosting?}
A redshift-corrected apparent brightness temperature exceeding the commonly adopted intrinsic brightness-temperature scale is generally interpreted as evidence for relativistic Doppler boosting. The intrinsic brightness temperature is often assumed to be close to the equipartition value of $T_{\rm b,eq}\simeq5\times10^{10}$ K~\citep{Readhead.94.apj}, although subsequent studies have suggested that the intrinsic limit may be somewhat lower~\citep{Lee.14.jkas,Homan.21.apj}.
In this EVN observation, the radio emission is resolved in the visibility-domain Gaussian model fitting, and 
the derived brightness temperature value is below the equipartition brightness temperature. This indicates that the measured brightness temperature does not provide sufficient evidence for significant Doppler boosting.
However, Doppler boosting may still be present in the target. Some multiwavelength-confirmed high-redshift blazars also exhibit relatively low VLBI brightness temperatures, suggesting that extreme Doppler boosting signatures are not always observed, at least among the limited number of high-redshift blazars studied with VLBI observations to date~\citep[e.g.,][]{Spingola.20.aa,Banados.25.na}.
Moreover, brightness temperatures measured from VLBI observations can depend on observing frequency and vary with time~\citep{Cheng.20.apjs}, implying that a single-epoch, single-frequency EVN measurement alone is insufficient to robustly constrain the degree of Doppler boosting, and future higher-resolution and multi-epoch VLBI observations will be needed to better constrain the Doppler boosting.

\subsection{Compactness}

We extrapolated the 1.4~GHz flux density measured by the Faint Images of the Radio Sky at Twenty Centimeters (FIRST) survey to 1.7~GHz using the low-resolution radio spectral index $\alpha=0.40$, defined as $S_{\nu}\propto\nu^{-\alpha}$ \citep{Ighina.24.aa}, obtaining $\sim6.2$~mJy.
The integrated flux density of the elliptical Gaussian component fitted to the EVN data is
$5.43\pm1.35$~mJy, corresponding to a recovered fraction of approximately $88\pm22$ per cent, considering only
the uncertainty in the EVN flux density.
The EVN measurement is consistent with the extrapolated FIRST flux density within the errors; therefore, these non-simultaneous measurements do not provide significant evidence for radio variability.
The agreement between these non-simultaneous measurements does not exclude intrinsic radio variability, given the sparse temporal sampling and the relatively large flux-density uncertainty.
Radio variability has been detected in other blazars
at $z>5$, including J1702+1301, PSO J0309+27, and
J0410$-$0139
\citep{Mufaharov.21.mn,An.23.mn,Belladitta.26.apj}.
Multi-epoch observations at the same frequency and
matched angular resolution are therefore warranted
to assess whether PSO J1011$-$01 also exhibits
radio variability.

\subsection{Multiwavelength Diagnostics of High-redshift Blazars}

Previous studies demonstrate that radio and X-ray observations may provide complementary but not always consistent diagnostics of relativistic jets in high-redshift quasars.
For example, J2220$+$0025 exhibits intense and spectrally hard X-ray emission characteristic of a blazar~\citep{Sbarrato.15.mn}, whereas arcsecond-scale VLA imaging and dual-frequency EVN observations at 1.7 and 5 GHz revealed a weak, low-brightness-temperature radio core embedded in a lobe-dominated, approximately FR II-like structure~\citep{Hodge.11.apj,Cao.17.mn}.
Another relevant comparison source is DES~J0141$-$5427, an exceptionally radio-luminous but ``X-ray-weak blazar'' at $z\simeq5$~\citep{Belladitta.19.aa}. 
Its X-ray-to-radio luminosity ratio is 
$\log(\mathrm{X_R})=9.96\pm0.30$, where 
$\mathrm{X_R}=L_{0.5-10\,{\rm keV}}/P_{1.4\,{\rm GHz}}$ has units of Hz.
Here, $L_{0.5-10\,\mathrm{keV}}$ is the
band-integrated X-ray luminosity in $\mathrm{erg\,s^{-1}}$,
and $P_{1.4\,\mathrm{GHz}}$ is the monochromatic radio
luminosity density at 1.4~GHz in
$\mathrm{erg\,s^{-1}\,Hz^{-1}}$.
This value lies at the low end of the distribution of low-redshift FSRQs, with only approximately $2\%$ of the comparison sample exhibiting similarly low X-ray-to-radio luminosity ratios~\citep{Belladitta.19.aa}.
Subsequent VLBI observations detected a compact, flat-spectrum radio component and provided independent support for its blazar nature, demonstrating that an
unusually weak X-ray component does not necessarily exclude the presence of a closely aligned relativistic jet~\citep{Gabany.23.pasa}.

However, the situation of PSO J1011$-$01 is different. Although no X-ray counterpart has been detected, its X-ray-to-radio luminosity ratio upper limit remains consistent with the distribution of low-redshift FSRQs. Therefore, the current X-ray non-detection does not indicate an intrinsically X-ray-weak jet, but rather reflects the insufficient sensitivity of available X-ray observations.
In this context, our high-resolution radio observations provide an independent diagnostic of the parsec-scale jet structure and offer additional support for its blazar interpretation.

\section{Summary}
We performed a 1.7 GHz EVN observation of the radio-selected, X-ray-nondetected blazar candidate PSO J1011$-$01 at $z=5.56$. 
The EVN observation reveals a resolved radio source on milliarcsecond scales, although separate core and jet components cannot be clearly distinguished.
The {fitted} component exhibits a high brightness temperature of  $5.9\times10^{8}$~K, 
supporting an AGN-related non-thermal
synchrotron origin for the detected radio emission.
However, it is not high enough to provide strong evidence for relativistic Doppler boosting.
The single-epoch observation at 1.7~GHz provides limited
constraints on Doppler boosting.
Future higher-resolution VLBI observations could separate
potential core and jet components, while multi-epoch
monitoring could enable proper-motion measurements of
identifiable jet components, thereby constraining the
jet kinematics.
The EVN observations recover nearly 90\% of the non-simultaneous radio flux density measured by previous arcsecond-resolution radio observations, indicating that most of the radio emission originates from compact parsec-scale structures.

PSO~J1011$-$01 adds to the small but growing population of high-redshift blazar candidates studied with high-resolution VLBI, while the X-ray constraints remain inconclusive because of the current non-detection. This highlights the complementary roles of VLBI and X-ray observations in constraining the nature and geometry of relativistic jets at high redshift.

\section*{Acknowledgements}
We thank the referee for insightful suggestions, which have significantly improved the draft.
This work was supported by the Development Project of
Science and Technology of Jilin Province (grant nos. 20260602043RC and 20250102012JC). Pengfei Jiang is supported by the National Key R\&D Program of China (grant No. 2024YFA1611504).
Ming Zhang is supported by the National Science Foundation of China (12173078).
Lang Cui is supported by the 
the Tianshan Talent Training Program (grant No. 2023TSYCCX0099). The European VLBI Network is a joint facility of independent European, African, Asian, and North American radio astronomy institutes. Scientific results from data presented in this publication are derived from the following EVN project code: EY053.

\section*{DATA AVAILABILITY}
The correlated visibility data from EVN experiment EY053
are archived in the EVN Data Archive
(\url{https://doi.org/10.48717/r8qt-xc31}).
The data are currently under a one-year proprietary period
and are expected to become publicly available on 20 March 2027.
Until then, they can be made available upon reasonable
request to the corresponding author.



\bibliographystyle{mnras}
\bibliography{example} 







\bsp	
\label{lastpage}
\end{document}